\documentclass[
twocolumn]{aastex701}

\usepackage{amsmath, amssymb}

\begin{document}

\title{{\it Gaia} DR4 Reveals the Coplanarity of Giant-Planet Pairs}

\author[0000-0001-9985-0643]{Caleb Lammers}
\affiliation{Department of Astrophysical Sciences, Princeton University, 4 Ivy Lane, Princeton, NJ 08544, USA}
\email{caleb.lammers@princeton.edu}

\author[0000-0001-9480-8526]{Juan I.\ Espinoza-Retamal}
\altaffiliation{51 Pegasi b Fellow}
\affiliation{Department of Astrophysical Sciences, Princeton University, 4 Ivy Lane, Princeton, NJ 08544, USA}
\email{jiespinozar@princeton.edu}

\author[0000-0002-4265-047X]{Joshua N.\ Winn}
\affiliation{Department of Astrophysical Sciences, Princeton University, 4 Ivy Lane, Princeton, NJ 08544, USA}
\email{jnwinn@princeton.edu}

\shorttitle{DR4: Coplanar Giants}
\shortauthors{Lammers et al.}

\begin{abstract}

Planetary systems that formed in a common plane can become misaligned through planet-planet scattering, secular interactions, and other dynamical disruptions. Although compact systems of small planets are known to be coplanar in general, much less is known about the geometry of systems with multiple giant planets. Here, we combine time-series astrometry from the {\it Gaia} mission's fourth data release with ${\approx}\,15{,}000$ previously published radial-velocity measurements to constrain the mutual inclinations of $34$ giant-planet pairs. Giant planets are generally well-aligned: all $15$ planet pairs with measurement precision better than $10^\circ$ have $i_\mathrm{mut}\,{<}\,25^\circ$. The population-level distribution is well described by a truncated Gaussian with $\sigma\,{=}\,15^{+4\circ}_{-3\circ}$. Thus, despite the substantial eccentricities in many of these systems, giant-planet pairs tend to be well aligned, with lower mutual inclinations than predicted by some models of planet-planet scattering.

\end{abstract}


\section{Introduction}
\label{sec:intro}

The Solar System's coplanarity helped to inspire the 18th-century nebular hypothesis, a precursor to the modern theory of planet formation in circumstellar disks. For exoplanet systems, measuring mutual inclinations -- the angles between orbital planes -- can help to distinguish systems that have remained coplanar since their formation from those that have been reshaped by  planet-planet scattering or other orbit-tilting processes \citep[e.g.,][]{Chatterjee2008, Terquem2013, Lai&Pu2017, Schultz2021, Zanazzi&Chiang2024}.

Mutual inclinations are difficult to measure with the Doppler and transit methods, because neither generally provides three-dimensional orbital information. Nevertheless, population-level analyses of transiting planets have shown that compact planetary systems have low mutual inclinations (${\sim}\,1^\circ$; \citealt{Fang&Margot2012, Fabrycky2014}). In some special cases, mutual inclinations of individual systems have been inferred from pulsar timing \citep{Konacki2003}, Doppler signatures of planet-planet interactions \citep[e.g.,][]{Correia2010, Nelson2016}, transit timing and duration variations \citep[e.g.,][]{Nesvorny2012, Dawson2014, Mills&Fabrycky2017}, and starspot-crossing events \citep[e.g.,][]{SanchisOjeda2012}.

The astrometric method provides the three-dimensional information needed to measure mutual inclinations without special circumstances, but to this point, it has been difficult to achieve the necessary astrometric precision. Previous measurements were based on Hubble Space Telescope astrometry combined with RVs \citep[e.g.,][]{Bean&Seifahrt2009, McArthur2010}; proper-motion anomalies measured by comparing {\it Hipparcos} and {\it Gaia} astrometry \citep[e.g.,][]{BardalezGagliuffi2021, Sang2026, Xiao2026b}; and transiting inner planets combined with astrometrically-detected outer planets \citep[e.g.,][]{DeRosa2020, Xuan&Wyatt2020, Espinoza-Retamal2023, An2025, Xiao2026a}.

Giant planets are of particular interest because of their often-large eccentricities and their ability to undergo strong gravitational scattering events. With the time-series astrometry included in the fourth data release (DR4) from the {\it Gaia} mission \citep{DR4content}, it has become possible to measure mutual inclinations for a large sample of giant-planet systems. This paper describes our identification and analysis of $34$ systems with multiple giant planets on $0.1$\,--\,$10$ AU orbits for which the combination of existing Doppler data and {\it Gaia} DR4 astrometry allows for meaningful constraints on mutual inclinations.

\section{Sample selection}
\label{sec:sample}

{\it Gaia} astrometry can constrain the two angles that are generally inaccessible to Doppler observations: inclination, $i$, and longitude of the ascending node, $\Omega$. A well-sampled orbit with $N$ along-scan measurements and a per-point (field-of-view) uncertainty $\sigma_\mathrm{fov}$ will constrain these angles with a precision of order $2\sigma_\mathrm{fov}/(\sqrt{N}\alpha)$, where $\alpha$ is the angular semi-major axis of the star's reflex motion. When the orbital period $P_\mathrm{orb}$ is longer than the observational baseline $T_\mathrm{obs}$, degeneracies with position and proper motion reduce the effective signal by a factor of order $(T_\mathrm{obs}/P_\mathrm{orb})^2$. Assuming the Doppler data provide tight constraints on all other parameters, and using $T_\mathrm{obs}\,{=}\,5.5$\,yr and $N\,{\approx}\,80$ (typical of DR4), a rough expectation for the mutual-inclination precision for a pair of planets is
\begin{align}
\nonumber
    \label{eqn:sigma_imut}
    \sigma_{i_\mathrm{mut}} &\approx 13^\circ\sqrt{\frac{1}{\mathrm{SNR_{eff,in}^2}} + \frac{1}{\mathrm{SNR_{eff,out}^2}}},~\mathrm{where}\\
    &\mathrm{SNR}_\mathrm{eff}  \equiv
\frac{\alpha}{\sigma_\mathrm{fov}}
\min\left[1,\left(\frac{T_\mathrm{obs}}{P_\mathrm{orb}}\right)^{\!\!2}\,\right].
\end{align}

\begin{figure}
\centering
\includegraphics[width=0.475\textwidth]{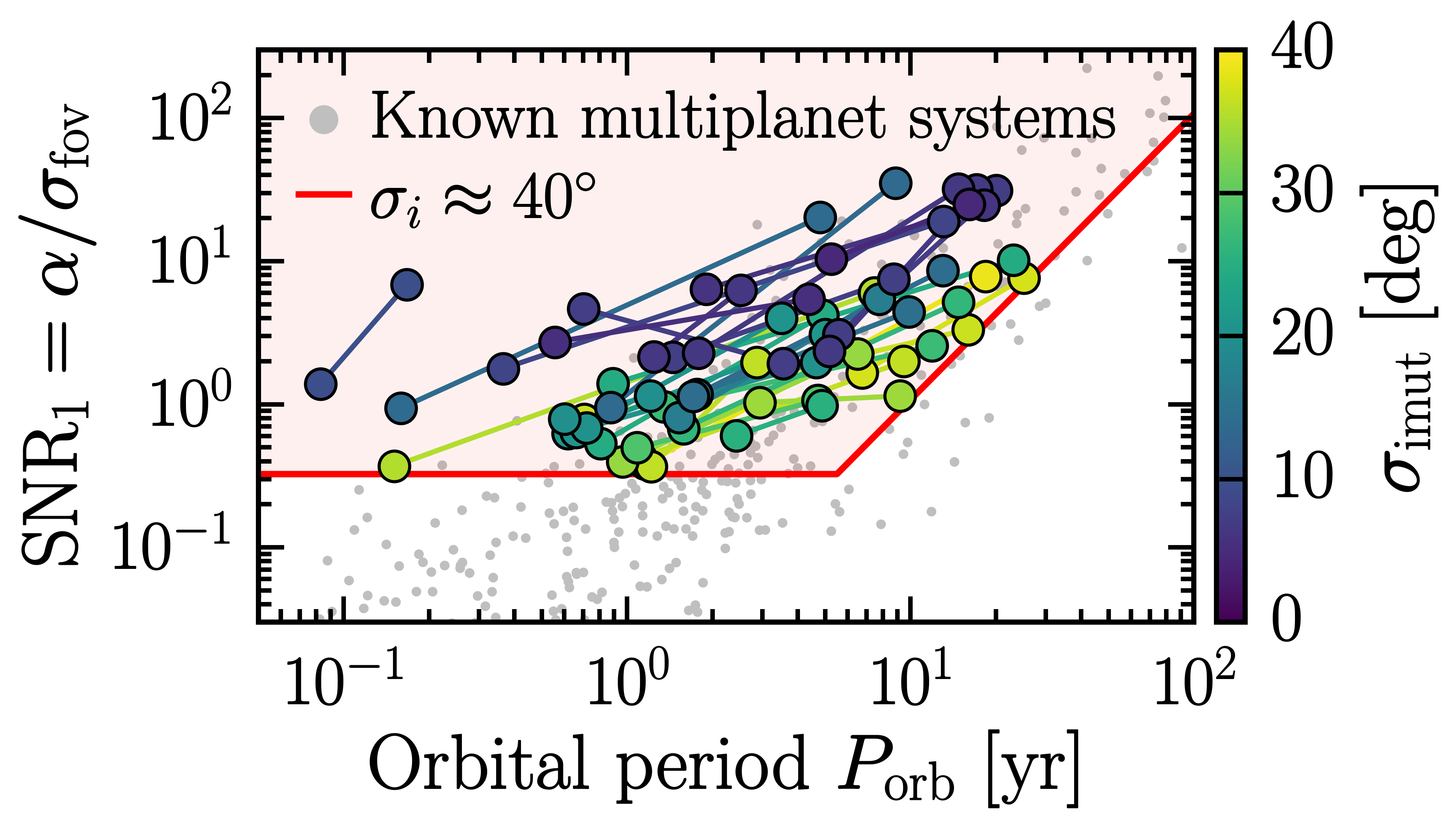}
\caption{Predicted mutual-inclination precision from the combination of {\it Gaia} DR4 and RVs for known multiplanet systems. Each point represents a planet, with its expected single-point astrometric signal-to-noise ratio plotted against its orbital period. The red lines demarcate the approximate boundary above which an individual planet's inclination can be measured within $40^\circ$. The points connected by lines represent the $34$ planet pairs in our sample, with colors indicating the predicted value of $\sigma_{i_\mathrm{mut}}$ using Equation~\ref{eqn:sigma_imut}.}
\label{fig:imut_estimates}
\end{figure}

\begin{figure*}
\centering
\includegraphics[width=0.95\textwidth]{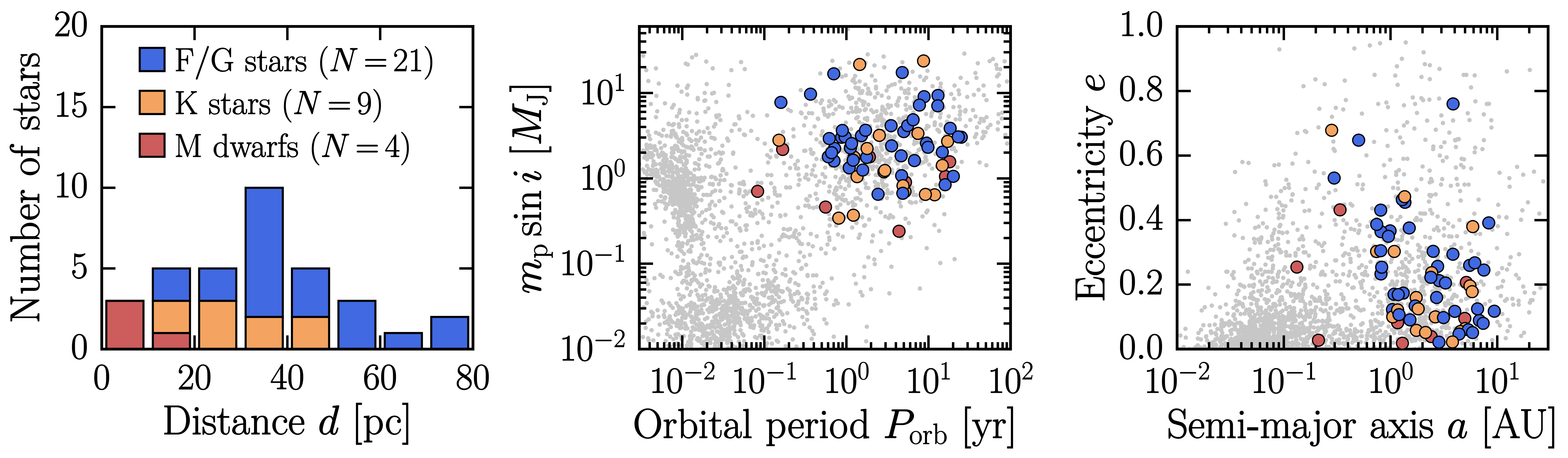}
\caption{Properties of the $34$-system sample, with other known planets shown in gray. The hosts are FGKM stars located within $80$~pc. They host giant planets on $\mathrm{AU}$-scale orbits, most of which exceed Jupiter's mass. Their eccentricities range from near $0.0$ to $0.8$. The proximity and low masses of the M dwarfs allow astrometric detection of lower-mass, shorter-period planets.}
\label{fig:planet_sample}
\end{figure*}

We searched the NASA Exoplanet Archive\footnote{\url{exoplanetarchive.ipac.caltech.edu}, accessed October 2026.} for systems with planet pairs for which Equation~\ref{eqn:sigma_imut} predicts $\sigma_{i_\mathrm{mut}}\,{<}\,40^\circ$ using the model for $\sigma_\mathrm{fov}(G)$ presented by \citet{Lammers&Winn2026},\footnote{We adopted the fairly permissive threshold of $40^\circ$ because the noise model was based on DR3 \citep{Holl2023}, and the precision was improved for DR4, especially for bright stars \citep{Hernandez2026}.} and for which the outer planet's orbit is fully sampled by the Doppler data (though not necessarily the {\it Gaia} data). This returned $34$ systems, which are shown in Figure~\ref{fig:imut_estimates}. They have FGKM host stars at distances between $4.7$ and $78$~pc, and planets with minimum masses $0.24$--$24\,M_\mathrm{J}$ and semi-major axes of $0.13$\,--\,$9.4$\,AU (Figure~\ref{fig:planet_sample}).

We compiled $14{,}498$ radial velocities (RVs) from the literature and from public databases, including DACE, CDS, and the ESO archive. We sought to include all available measurements, avoiding duplicate observations, and adopting the most precise and homogeneous reductions when there were multiple options. Occasional large outliers were discarded to avoid biasing the orbit fits. We also omitted small, imprecise RV datasets that unnecessarily increased the computational cost (for systems like GJ 876), and performed nightly binning when RV datasets were excessively large (for HD 160691). The compilation will be made publicly available upon publication of this paper.

\section{Fitting procedure}
\label{sec:joint_fits}

We jointly fitted the RVs and {\it Gaia} DR4 epoch astrometry using the \texttt{gaiamockplus} code.\footnote{Available at \url{github.com/CalebLammers/gaiamockplus} and built on \texttt{gaiamock} \citep{ElBadry2024}.} The astrometric data consist of along-scan positions and uncertainties, scan angles, and parallax factors \citep{Hernandez2026}. We combined the individual CCD measurements used in the {\it Gaia} astrometric solution into field-of-view transit measurements using inverse-variance weighting.

We modeled the stellar motion as the sum of Keplerian reflex orbits, along with the usual astrometric parameters (position, proper motion, and parallax). Each planet was described by seven parameters: mass $m_p$, orbital period $P_\mathrm{orb}$, eccentricity $e$, argument of periastron $\omega$, inclination $i$, longitude of the ascending node $\Omega$, and orbital phase. Phase was expressed as $\lambda_0\,{\equiv}\,\omega\,{+}\,M_0$, where $M_0$ is the mean anomaly at the {\it Gaia} DR4 reference epoch, J2017.5. We also fitted for RV zero-points and jitter parameters for each instrument, and an astrometric jitter parameter. For four systems (HD 37124, $\upsilon$~And, HD\,125612, and HD\,204313), a third planet was included in the model, and two additional planets were included for GJ 876, HD 160691, HD 141399. Most of these planets had negligible astrometric signals ($\mathrm{SNR}_\mathrm{eff}\,{\lesssim}\,0.2$) and were only included in the RV calculation. For seven systems (GJ 876, HD 160691, HD 82943, $\upsilon$~And, HD 37124, HD 128311, and HD 202206), strong planet-planet interactions made it necessary to use $N$-body integrations instead of Keplerian orbits. For these systems, RVs and astrometric orbits were calculated using the \texttt{WHFast} integrator in the open-source code \texttt{REBOUND} \citep{Rein&Liu2012, Rein&Tamayo2015} with a timestep of $5$\% of the innermost planet's orbital period.\footnote{Finer time steps of $P_\mathrm{c}/100$ and $P_\mathrm{c}/80$ proved necessary for HD 82943 and GJ 876, respectively.}

We obtained posterior distributions with the \texttt{dynesty} nested sampler \citep{Speagle2020}, with analytical handling of the parameters that enter the model linearly (i.e., proper motions, position offsets, and RV offsets).\footnote{We used the static nested sampler with $2000$ live points, multi-ellipsoid bounding, and random-direction slice sampling. Sampling was stopped when the estimated remaining contribution to the log-evidence fell below $\Delta\ln Z\,{=}\,2$.} We sampled $i$, $\Omega$, and $\omega$ from isotropic distributions, periods and masses from log-uniform distributions, and eccentricities from the Beta distribution of \citet{Kipping2013}. Stellar masses were taken from the literature. The full prior specification is included for one system in Appendix~\ref{sec:parameters}. We adopted a uniform prior on $i_\mathrm{mut}$, rather than $\cos i_\mathrm{mut}$, to avoid suppressing $i_{\rm mut}\,{\approx}\,0^\circ$ solutions. This choice also facilitated the population-level analysis described in Section~\ref{sec:HB} by providing better sampling of nearly coplanar configurations and simplifying the correction for the individual-system priors.

\begin{figure*}
\centering
\includegraphics[width=0.95\textwidth]{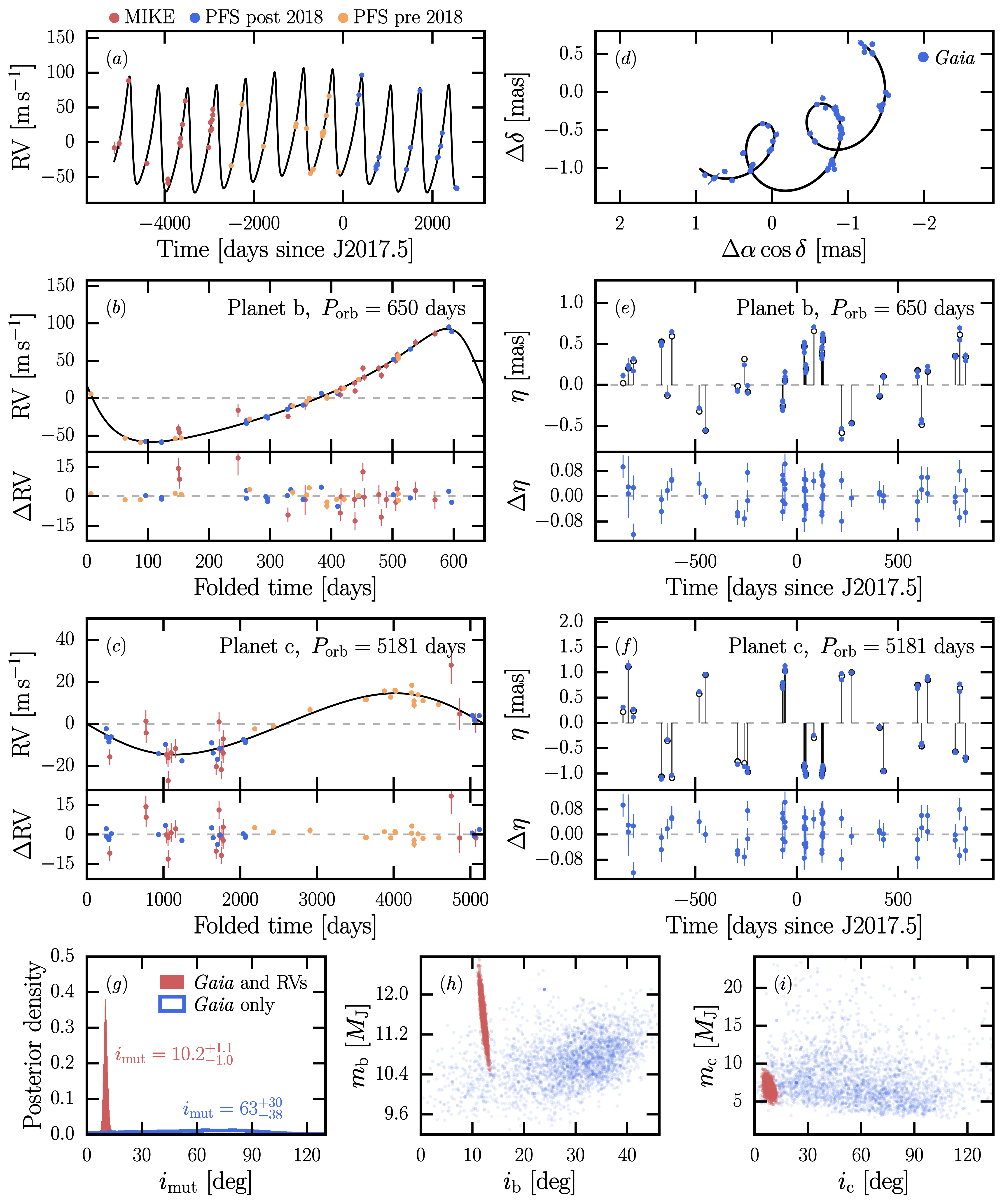}
\caption{{\bf HD 164604:} Results of the joint fit to {\it Gaia} DR4 astrometry and literature RVs. {\it (a)} RV time series collected from the literature and the best-fit model.
{\it (b)} Planet b's phase-folded RVs, with planet c's contribution removed.
{\it (c)} Planet c's phase-folded RVs.
{\it (d)} {\it Gaia}'s astrometric time series, visualized in the sky plane by projecting the along-scan residuals onto the best-fit orbital solution.
{\it (e)} Along-scan astrometric measurements induced by planet b.
{\it (f)} Along-scan astrometric measurements induced by planet c.
{\it (g)} Constraints on the mutual inclination from the joint fit, and from {\it Gaia} alone. 
{\it (h)} and {\it (i)} Constraints on the planets' masses and inclinations.}
\label{fig:HD164604}
\end{figure*}

For comparison with the joint fits, we also fitted the {\it Gaia} data alone. In this case, there are discrete degeneracies because each orbit cannot be distinguished from its mirror reflection in the sky plane. To ease the computational burden, we restricted $\Omega$ to the range [$0$, $\pi$] and duplicated the posterior by applying the exact symmetry transformation $(\omega,\,\Omega,\,\lambda_0)\,{\to}\,(\omega\,{+}\,\pi,\,\Omega\,{+}\,\pi,\,\lambda_0\,{+}\,\pi)$ to both planets. As an illustration of the results, Figure~\ref{fig:HD164604} shows the results for HD~164604, one of the most favorable systems in our sample. Every system's posterior had a large effective sample size (${\gtrsim}\,6000$), suggesting successful convergence.

\section{System-by-System Results}
\label{sec:system_results}

\begin{figure}
\centering
\includegraphics[width=0.475\textwidth]{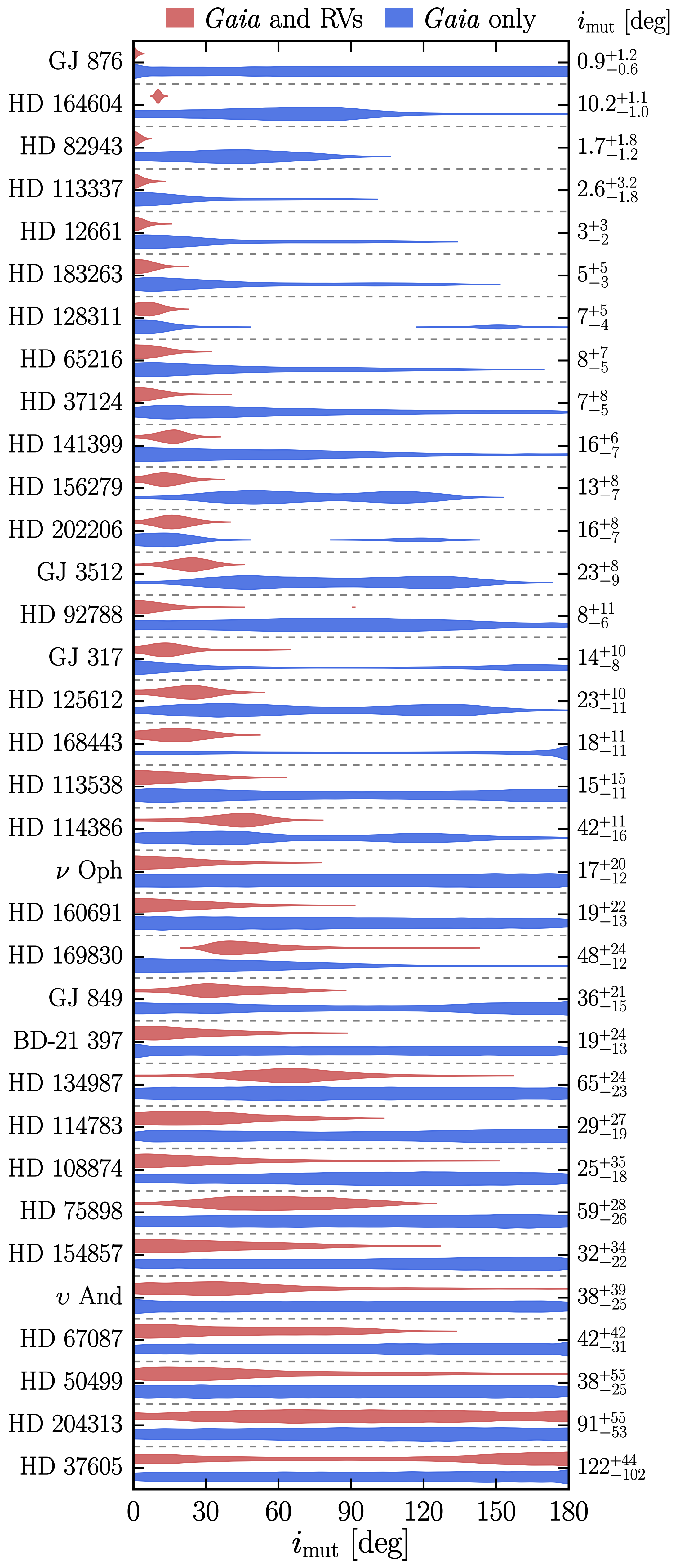}
\caption{Constraints on the mutual inclination $i_\mathrm{mut}$ for each of the $34$ giant planet pairs. Systems are ordered by uncertainty from the joint RV+Gaia fit. Red violins show the posteriors from our joint fits, and blue violins show posteriors from {\it Gaia} alone. Violin widths indicate posterior density. On its own, {\it Gaia} provides weak constraints for all but a few systems. The RV data usually provide huge gains. The median $i_\mathrm{mut}$ precision across all systems was $12^\circ$. For weakly constrained systems, the posteriors are similar to the uniform prior.}
\label{fig:imut_posteriors}
\end{figure}

The mutual-inclination constraints for all $34$ systems are summarized in Figure~\ref{fig:imut_posteriors}. The median mutual inclination precision is $\sigma_{i_\mathrm{mut}}\,{\approx}\,12^\circ$, and $15$ systems have $\sigma_{i_\mathrm{mut}}\,{\lesssim}\,10^\circ$.  In most cases, the inclusion of RV data provided huge gains, tightening $\sigma_{i_\mathrm{mut}}$ by a median factor of $5.0$. For many systems, mutual inclinations of only a few degrees are consistent with the data. Nine systems have $i_\mathrm{mut}\,{<}\,20^\circ$ at $90$\% confidence. The preference for $i_\mathrm{mut}\,{\approx}\,90^\circ$ in systems near the bottom of Figure~\ref{fig:imut_posteriors} is because the results are dominated by the uniform prior.

Previous mutual-inclination constraints are available for a few systems in the sample. For $\upsilon$~And, \citet{McArthur2010} reported nearly face-on orbits and $i_\mathrm{mut}\,{=}\,30\,{\pm}\,1^\circ$ based on {\it HST} astrometry. \citet{Sozzetti2026} found that {\it Gaia} DR4 astrometry implies a more edge-on configuration. Our analysis, which improved the RV model by including the contribution of the hot Jupiter and accounting for planet-planet interactions, confirms edge-on orbits ($i_c\,{=}\,92^{+24\circ}_{-29\circ}$, $i_d\,{=}\,102^{+7\circ}_{-8\circ}$). Given the prominence of $\upsilon$~And as one of the earliest reported examples of misaligned planetary orbits, it is noteworthy that {\it Gaia} data conflict with the earlier results at the ${>}\,5\sigma$ level.

HD 202206's nature has been debated in the literature. RV observations suggested the existence of a brown dwarf with a super-Jupiter companion near the $5$:$1$ resonance \citep{Correia2005, Couetdic2010}. {\it HST} astrometry implied a coplanar face-on configuration ($i\,{\approx}\,10^\circ$; \citealt{BenedictHarrison2017}), in which case the inner brown dwarf is actually a star, and the pair is accompanied by a circumbinary companion. \citet{Cao2026} argued against this interpretation based on {\it Hipparcos}-{\it Gaia} astrometry. Like \citet{Sozzetti2026}, our analysis supports the interpretation of the system as consisting of a single star orbited by a brown dwarf and a giant planet, with masses $m_b\,{=}\,20.2^{+0.6}_{-0.6}\,M_\mathrm{J}$ and $m_c\,{=}\,2.7^{+0.1}_{-0.1}\,M_\mathrm{J}$ and near-coplanar orbits ($i\,{\approx}\,120^\circ$).

HD 164604's low mutual inclination, $10.2^{+1.1\circ}_{-1.0\circ}$, is consistent with one of the solution modes ($5.0^{+3.7\circ}_{-2.2\circ}$) reported by \citet{Xiao2026b} based on {\it Hipparcos} and pre-DR4 {\it Gaia} astrometry. Although \citet{Xiao2026b} argued in favor of the alternative retrograde solution on the grounds of dynamical stability, our joint analysis rules out the retrograde configuration.

After accounting for the strong planet-planet interactions in the GJ~876 system, we measured a very low mutual inclination between
planets b and c: $0.9^{+1.2\circ}_{-0.6\circ}$. This is consistent with constraints from earlier {\it HST} astrometry ($5.0^{+3.9\circ}_{-2.3^\circ}$; \citealt{Bean&Seifahrt2009}) and from dynamical modeling (${<}\,2.6^\circ$; \citealt{Nelson2016}).

For nine of the $34$ systems in our sample, \citet{Sozzetti2026} reported mutual inclinations, without uncertainties. Our measurements agree for six of the nine systems, the exceptions being GJ 876, HD 168443, and HD 82943. In each case, we found the mutual inclinations to be lower than reported by the {\it Gaia} team: $0.9^{+1.2\circ}_{-0.6\circ}$, $18^{+11\circ}_{-11\circ}$, and $1.7^{+1.8\circ}_{-1.2\circ}$ (ours) versus $36^\circ$, $59^\circ$, and $8^\circ$ \citep{Sozzetti2026}. For GJ 876, the likely reason for the difference is that \citet{Sozzetti2026} neglected planet-planet interactions. For HD 82943, planet-planet interactions might also be the culprit. For HD 168443, the disagreement is over planet b's inclination, and is probably connected to the weakness of the astrometric signal.

\section{The Mutual Inclination Distribution}
\label{sec:HB}

\begin{figure*}
\centering
\includegraphics[width=0.95\textwidth]{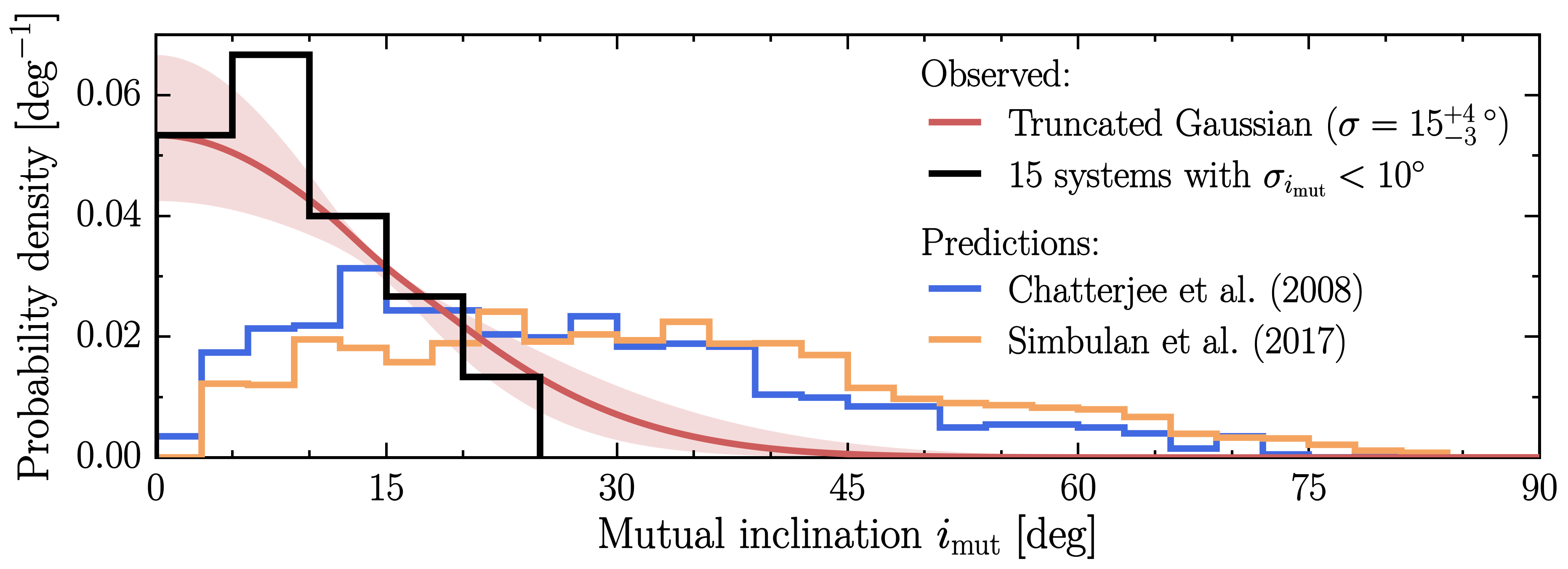}
\caption{Constraints on the $i_\mathrm{mut}$ distribution from the hierarchical Bayesian analysis. Although the plot extends only to $90^\circ$, mutual inclinations as high as $180^\circ$ could have been detected.  The $34$-system sample is well described by a truncated Gaussian distribution with a scale parameter of about $15^\circ$. The shaded region highlights the $1\sigma$ credible interval. The $15$ highest-precision measurements are shown in the black histogram. Predictions from the planet-planet scattering simulations of \citet{Chatterjee2008} and \citet{Simbulan2017} are shown as colored histograms. These simulations seem to predict too few aligned systems and too many misaligned systems.}
\label{fig:imut_posterior}
\end{figure*}

We used the individual mutual-inclination posteriors to infer the population-level distribution through a hierarchical Bayesian analysis. For a distribution $f(i_\mathrm{mut} | \vec{\beta})$ with parameters $\vec{\beta}$, the likelihood is approximately
\begin{equation}
    \label{eqn:hierarchical_likelihood}
    \mathcal{L}(\vec{\beta}) \propto 
    \prod_{n = 1}^{N_\mathrm{sys}} 
    \left\langle
    \frac{f\!\left(i_{\mathrm{mut},n} \mid \vec{\beta}\right)}{p_0\!\left(i_{\mathrm{mut},n}\right)}
    \right\rangle,
\end{equation}
where the angular brackets denote an average
over posterior samples \citep[e.g.,][]{Hogg2010, Bowler2020, Dong2021}, and $p_0(i_{\mathrm{mut,}n})\,{=}\,1$ is the uniform mutual-inclination prior.

Figure~\ref{fig:imut_posterior} shows the hierarchical posterior, assuming the $i_\mathrm{mut}$ distribution is a truncated Gaussian with a uniform prior on the scale parameter $\sigma$. We measured $\sigma\,{=}\,15^{+4\circ}_{-3\circ}$ based on the set of $34$ systems. This result was insensitive to the prior; a log-uniform $\sigma$ prior and a uniform prior on $\langle \cos i_\mathrm{mut} \rangle$ both yielded $\sigma\,{\approx}\,15^\circ$.

We tested other $i_\mathrm{mut}$ distributions too. A Rayleigh distribution with scale parameter $\sigma\,{\approx}\,10^\circ$ provides a moderate description of the data but predicts too few systems with $i_\mathrm{mut}\,{\approx}\,0^\circ$. The truncated Gaussian is preferred with a Bayes factor $B\,{\approx}\,100$. A mixture model was also tried, in which a fraction $w$ of the systems are drawn from an isotropic distribution and the rest are from a truncated Gaussian. The resulting posterior is dominated by the Gaussian term, with $w\,{<}\,0.17$ at $95$\% confidence.

Finally, we repeated the analysis on a more restricted sample that is more uniform in stellar and planetary parameters. First, we excluded the four exceptionally nearby (${\lesssim}\,20$\,pc) M-dwarf systems. This had little effect: the recovered Gaussian scale parameter was still $\sigma\,{=}\,15^{+4\circ}_{-3\circ}$. Second, we tried additionally excluding the four systems hosting a companion with a median mass above $13\,M_\mathrm{J}$, leaving $26$ FGK-type stars hosting ${<}\,13\,M_\mathrm{J}$ planets. We obtained consistent results ($\sigma\,{=}\,16^{+5\circ}_{-4\circ}$).
 
\section{Summary and Discussion}
\label{sec:discussion}

We combined {\it Gaia} DR4 astrometry with long-term Doppler observations to constrain the mutual inclinations of giant planets in $34$ systems. Aligned systems were common: all systems with $\sigma_{i_\mathrm{mut}}\,{<}\,10^\circ$ have mutual inclinations below ${\approx}\,25^\circ$, and none of the systems showed evidence for nearly perpendicular or retrograde configurations. Although systems like GJ 876, HD 82943, and HD 113337 are as flat as the Solar System, with mutual inclinations of at most a few degrees, the population does include systems with mutual inclinations exceeding $10^\circ$ (e.g., HD 164604, HD 141399, and GJ 3512), making them less flat than compact systems of multiple transiting planets. These mildly misaligned systems do not otherwise stand out from the sample, in terms of stellar or planetary properties. Intriguingly, all four systems near the $2$:$1$ mean-motion resonance (GJ 876, HD 82943, HD 128311, and HD 37124) are consistent with coplanar orbits. Overall, the population of giant-planet pairs is well described by a truncated Gaussian distribution of mutual inclinations with a scale parameter of $\sigma\,{=}\,15^{+4\circ}_{-3\circ}$.

Planet-planet scattering is a possible source of orbital misalignments. Figure~\ref{fig:imut_posterior} compares our inferred mutual-inclination distribution with predictions from two sets of $N$-body simulations: \citet{Chatterjee2008}, who modeled three giant planets with unequal masses and \citet{Simbulan2017}, who investigated four- and five-planet systems inspired by the HL~Tau protoplanetary disk. Both of these simulations predict larger mutual inclinations than we observe. The three-planet simulations of \citet{Raymond2010} predict somewhat lower mutual inclinations, which agree better with our constraints.

These comparisons can only be illustrative, since the simulations differ in their initial conditions and treatment of surviving systems, and do not account for our observational selection criteria. The predicted mutual inclinations depend on the initial number of planets, their masses and orbital spacings, and the presence of any residual disk material. For example, planets of comparable mass tend to have a larger number of close encounters, and produce larger mutual inclinations, than planets of very unequal mass \citep{Raymond2010, Simbulan2017}. We searched for but did not find any such correlations.

Other mechanisms for exciting mutual inclinations include resonant interactions during migration \citep{Thommes&Lissauer2003, Lee&Thommes2009}, secular resonances during disk dispersal \citep{Zanazzi&Chiang2024}, perturbations from distant companions \citep{Lai&Pu2017}, and warped or broken disks \citep[e.g.,][]{Thies2011, Kraus2020, Kuffmeier2021}. Dramatic misalignments are not present in our sample, but nonetheless there are instances of misalignment that warrant explanations (e.g., HD 164604).

Perhaps the most striking feature of our results is the coexistence of low mutual inclinations and high orbital eccentricities. For example, HD 156279 b and c have $i_\mathrm{mut}\,{=}\,13^{+8\circ}_{-7\circ}$ despite having eccentricities of $e_b\,{=}\,0.65$ and $e_c\,{=}\,0.26$. Apparently, the process responsible for exciting eccentricities of many giant planets is not as effective at exciting inclinations. Modeling the joint distribution of eccentricity and mutual inclination may therefore provide a more discriminating test of dynamical models than either distribution alone. Overall, the population-level mutual-inclination distribution offers a new opportunity to test models of the dynamical evolution of giant-planet systems.

\begin{acknowledgments}

We are grateful to the {\it Gaia} team for producing a dataset of remarkable scientific value. We thank Simon Albrecht, Lauren Biddle, Kamil Kalinowski, and Kevin Schlaufman for helpful discussions. C.L.\ acknowledges support from a Natural Sciences and Engineering Research Council of Canada (NSERC) Postgraduate Scholarship. J.I.E.-R.\ acknowledges support from the Heising-Simons Foundation 51 Pegasi b Fellowship.

This work has made use of data from the European Space Agency (ESA) mission {\it Gaia} (\url{https://www.cosmos.esa.int/gaia}), processed by the Gaia Data Processing and Analysis Consortium (DPAC, \url{https://www.cosmos.esa.int/web/gaia/dpac/consortium}). Funding for the DPAC has been provided by national institutions, in particular the institutions participating in the Gaia Multilateral Agreement.

We are pleased to acknowledge that the work reported in this paper was substantially performed using the Princeton Research Computing resources at Princeton University, which is a consortium of groups led by the Princeton Institute for Computational Science and Engineering (PICSciE) and the Office of Information Technology’s Research Computing.

Anthropic’s AI tools ``Claude Opus 5'' and ``Claude Opus 5.5'' were used for code development, literature review, and collecting published data. AI-generated content was reviewed and edited by the authors, who take responsibility for the content of this manuscript.

\end{acknowledgments}

\appendix

\section{System parameters}
\label{sec:parameters}

\startlongtable
\begin{deluxetable}{lccc}
\tabletypesize{\footnotesize}
\tablewidth{0pt}
\tablecaption{Parameters from the Joint Astrometry and RV Fits\label{tab:posteriors}}
\tablehead{\colhead{Parameter} & \colhead{Unit} & \colhead{Prior} & \colhead{Posterior}}
\startdata
\cutinhead{HD 164604}
\sidehead{Star}
Parallax, $\varpi$ & mas & $\mathcal{U}(23.0, 27.0)$ & $25.00 \pm 0.01$ \\
Stellar mass, $M_\star$ & $M_\odot$ & Fixed & $0.77$ \\
\hline
\sidehead{Planet b}
Period, $P_b$ & d & $\log\mathcal{U}(519, 811)$ & $650^{+2}_{-1}$ \\
Eccentricity, $e_b$ & \nodata & $\mathcal{B}(0.867, 3.03)$ & $0.45 \pm 0.01$ \\
Inclination, $i_b$ & deg & $\sin i$ & $12.2 \pm 0.4$ \\
Long.\ of node, $\Omega_b$ & deg & $\mathcal{U}(0, 360)$ & $94 \pm 2$ \\
Arg.\ of periastron, $\omega_b$ & deg & $\mathcal{U}(0, 360)$ & $59 \pm 2$ \\
Mean arg.\ of latitude, $\lambda_{0,b}$ & deg & $\mathcal{U}(0, 360)$ & $166.0^{+0.8}_{-0.9}$ \\
Mass, $m_b$ & $M_\mathrm{J}$ & $\log\mathcal{U}(0.03, 80)$ & $11.5 \pm 0.3$ \\
\hline
\sidehead{Planet c}
Period, $P_c$ & d & $\log\mathcal{U}(4047, 6945)$ & $5300 \pm 200$ \\
Eccentricity, $e_c$ & \nodata & $\mathcal{B}(0.867, 3.03)$ & $0.06^{+0.07}_{-0.05}$ \\
Inclination, $i_c$ & deg & $\sin i$ & $8^{+2}_{-1}$ \\
Long.\ of node, $\Omega_c$ & deg & $\mathcal{U}(0, 360)$ & $151^{+8}_{-7}$ \\
Arg.\ of periastron, $\omega_c$ & deg & $\mathcal{U}(0, 360)$ & $70 \pm 60$ \\
Mean arg.\ of latitude, $\lambda_{0,c}$ & deg & $\mathcal{U}(0, 360)$ & $56^{+5}_{-6}$ \\
Mass, $m_c$ & $M_\mathrm{J}$ & $\log\mathcal{U}(0.03, 80)$ & $7.0 \pm 0.7$ \\
\hline
\sidehead{Derived}
Mutual inclination, $i_\mathrm{mut}$ & deg & $\mathcal{U}(0, 180)$ & $10 \pm 1$ \\
\hline
\sidehead{Additional parameters}
RV jitter, MIKE & m\,s$^{-1}$ & $\mathcal{U}(0, 25)$ & $7 \pm 2$ \\
RV jitter, PFS post 2018 & m\,s$^{-1}$ & $\mathcal{U}(0, 25)$ & $2.8^{+0.8}_{-0.6}$ \\
RV jitter, PFS pre 2018 & m\,s$^{-1}$ & $\mathcal{U}(0, 25)$ & $2.4^{+0.9}_{-0.7}$ \\
Astrometric jitter & $\mu$as & $\mathcal{U}(0, 1000)$ & $42^{+7}_{-6}$ \\
$\Delta\alpha^*$ offset & mas & flat & $0.5 \pm 0.1$ \\
$\Delta\delta$ offset & mas & flat & $0.6 \pm 0.2$ \\
$\mu_{\alpha^*}$ & mas\,yr$^{-1}$ & flat & $-34.22 \pm 0.04$ \\
$\mu_\delta$ & mas\,yr$^{-1}$ & flat & $-42.14 \pm 0.04$ \\
RV offset, MIKE & m\,s$^{-1}$ & flat & $-5 \pm 4$ \\
RV offset, PFS post 2018 & m\,s$^{-1}$ & flat & $7 \pm 2$ \\
RV offset, PFS pre 2018 & m\,s$^{-1}$ & flat & $20 \pm 2$ \\
\enddata
\tablecomments{
$\mathcal{U}$: uniform; $\log\mathcal{U}$: log-uniform; $\mathcal{B}$: beta distribution; $\sin i$: isotropic orbit orientations. 
$\lambda_0\,{\equiv}\,\omega\,{+}\,M_0$, where $M_0$ is the mean anomaly at the reference epoch J2017.5;
$\Omega$ and $\omega$ refer to the photocenter orbit. Position offsets were measured at J2017.5. A uniform prior was placed on the mutual inclination during sampling. Only a portion of this table is shown here.}
\end{deluxetable}

The constraints from the nested sampling analysis of Section~\ref{sec:joint_fits} are provided in Table~\ref{tab:posteriors}. The full table will be made available in the published version of the paper and the code accompanying this paper.
 
\bibliography{refs}{}

\begin{thebibliography}{}
\expandafter\ifx\csname natexlab\endcsname\relax\def\natexlab#1{#1}\fi
\providecommand{\url}[1]{\href{#1}{#1}}
\providecommand{\dodoi}[1]{doi:~\href{http://doi.org/#1}{\nolinkurl{#1}}}
\providecommand{\doeprint}[1]{\href{http://ascl.net/#1}{\nolinkurl{http://ascl.net/#1}}}
\providecommand{\doarXiv}[1]{\href{https://arxiv.org/abs/#1}{\nolinkurl{https://arxiv.org/abs/#1}}}

\bibitem[{Q. {An} {et~al.}(2025){An}, {Lu}, {Brandt}, {Brandt}, \& {Li}}]{An2025}
{An}, Q., {Lu}, T., {Brandt}, G.~M., {Brandt}, T.~D., \& {Li}, G. 2025, \bibinfo{title}{{Significant Mutual Inclinations Between the Stellar Spin and the Orbits of Both Planets in the HAT-P-11 System},} \aj, 169, 22, \dodoi{10.3847/1538-3881/ad90b4}

\bibitem[{D.~C. {Bardalez Gagliuffi} {et~al.}(2021){Bardalez Gagliuffi}, {Faherty}, {Li}, {Brandt}, {Williams}, {Brandt}, \& {Gelino}}]{BardalezGagliuffi2021}
{Bardalez Gagliuffi}, D.~C., {Faherty}, J.~K., {Li}, Y., {et~al.} 2021, \bibinfo{title}{{14 Her: A Likely Case of Planet-Planet Scattering},} \apjl, 922, L43, \dodoi{10.3847/2041-8213/ac382c}

\bibitem[{J.~L. {Bean} \& A. {Seifahrt}(2009){Bean} \& {Seifahrt}}]{Bean&Seifahrt2009}
{Bean}, J.~L., \& {Seifahrt}, A. 2009, \bibinfo{title}{{The architecture of the GJ 876 planetary system. Masses and orbital coplanarity for planets b and c},} \aap, 496, 249, \dodoi{10.1051/0004-6361/200811280}

\bibitem[{G.~F. {Benedict} \& T.~E. {Harrison}(2017){Benedict} \& {Harrison}}]{BenedictHarrison2017}
{Benedict}, G.~F., \& {Harrison}, T.~E. 2017, \bibinfo{title}{{HD 202206: A Circumbinary Brown Dwarf System},} \aj, 153, 258, \dodoi{10.3847/1538-3881/aa6d59}

\bibitem[{B.~P. {Bowler} {et~al.}(2020){Bowler}, {Blunt}, \& {Nielsen}}]{Bowler2020}
{Bowler}, B.~P., {Blunt}, S.~C., \& {Nielsen}, E.~L. 2020, \bibinfo{title}{{Population-level Eccentricity Distributions of Imaged Exoplanets and Brown Dwarf Companions: Dynamical Evidence for Distinct Formation Channels},} \aj, 159, 63, \dodoi{10.3847/1538-3881/ab5b11}

\bibitem[{Y. {Cao} {et~al.}(2026){Cao}, {Lee}, {Reffert}, {Trifonov}, \& {Stefanov}}]{Cao2026}
{Cao}, Y., {Lee}, M.~H., {Reffert}, S., {Trifonov}, T., \& {Stefanov}, S. 2026, \bibinfo{title}{{Dynamical analysis of the 5:1 mean-motion resonance of the HD202206 system},} \aap, 711, A229, \dodoi{10.1051/0004-6361/202660788}

\bibitem[{S. {Chatterjee} {et~al.}(2008){Chatterjee}, {Ford}, {Matsumura}, \& {Rasio}}]{Chatterjee2008}
{Chatterjee}, S., {Ford}, E.~B., {Matsumura}, S., \& {Rasio}, F.~A. 2008, \bibinfo{title}{{Dynamical Outcomes of Planet-Planet Scattering},} \apj, 686, 580, \dodoi{10.1086/590227}

\bibitem[{A.~C.~M. {Correia} {et~al.}(2005){Correia}, {Udry}, {Mayor}, {Laskar}, {Naef}, {Pepe}, {Queloz}, \& {Santos}}]{Correia2005}
{Correia}, A.~C.~M., {Udry}, S., {Mayor}, M., {et~al.} 2005, \bibinfo{title}{{The CORALIE survey for southern extra-solar planets. XIII. A pair of planets around HD{\,}202206 or a circumbinary planet?},} \aap, 440, 751, \dodoi{10.1051/0004-6361:20042376}

\bibitem[{A.~C.~M. {Correia} {et~al.}(2010){Correia}, {Couetdic}, {Laskar}, {Bonfils}, {Mayor}, {Bertaux}, {Bouchy}, {Delfosse}, {Forveille}, {Lovis}, \& et~al.}]{Correia2010}
{Correia}, A.~C.~M., {Couetdic}, J., {Laskar}, J., {et~al.} 2010, \bibinfo{title}{{The HARPS search for southern extra-solar planets. XIX. Characterization and dynamics of the GJ 876 planetary system},} \aap, 511, A21, \dodoi{10.1051/0004-6361/200912700}

\bibitem[{J. {Couetdic} {et~al.}(2010){Couetdic}, {Laskar}, {Correia}, {Mayor}, \& {Udry}}]{Couetdic2010}
{Couetdic}, J., {Laskar}, J., {Correia}, A.~C.~M., {Mayor}, M., \& {Udry}, S. 2010, \bibinfo{title}{{Dynamical stability analysis of the HD 202206 system and constraints to the planetary orbits},} \aap, 519, A10, \dodoi{10.1051/0004-6361/200913635}

\bibitem[{R.~I. {Dawson} {et~al.}(2014){Dawson}, {Johnson}, {Fabrycky}, {Foreman-Mackey}, {Murray-Clay}, {Buchhave}, {Cargile}, {Clubb}, {Fulton}, {Hebb}, {Howard}, {Huber}, {Shporer}, \& {Valenti}}]{Dawson2014}
{Dawson}, R.~I., {Johnson}, J.~A., {Fabrycky}, D.~C., {et~al.} 2014, \bibinfo{title}{{Large Eccentricity, Low Mutual Inclination: The Three-dimensional Architecture of a Hierarchical System of Giant Planets},} \apj, 791, 89, \dodoi{10.1088/0004-637X/791/2/89}

\bibitem[{R.~J. {De Rosa} {et~al.}(2020){De Rosa}, {Dawson}, \& {Nielsen}}]{DeRosa2020}
{De Rosa}, R.~J., {Dawson}, R., \& {Nielsen}, E.~L. 2020, \bibinfo{title}{{A significant mutual inclination between the planets within the {\ensuremath{\pi}} Mensae system},} \aap, 640, A73, \dodoi{10.1051/0004-6361/202038496}

\bibitem[{J. {Dong} {et~al.}(2021){Dong}, {Huang}, {Dawson}, {Foreman-Mackey}, {Collins}, {Quinn}, {Lissauer}, {Beatty}, {Quarles}, {Sha}, {Shporer}, {Guo}, {Kane}, {Abe}, {Barkaoui}, {Benkhaldoun}, {Brahm}, {Bouchy}, {Carmichael}, {Collins}, {Conti}, {Crouzet}, {Dransfield}, {Evans}, {Gan}, {Ghachoui}, {Gillon}, {Grieves}, {Guillot}, {Hellier}, {Jehin}, {Jensen}, {Jord{\'a}n}, {Kamler}, {Kielkopf}, {M{\'e}karnia}, {Nielsen}, {Pozuelos}, {Radford}, {Schmider}, {Schwarz}, {Stockdale}, {Tan}, {Timmermans}, {Triaud}, {Wang}, {Ricker}, {Vanderspek}, {Latham}, {Seager}, {Winn}, {Jenkins}, {Mireles}, {Yahalomi}, {Morgan}, {Vezie}, {Quintana}, {Rose}, {Smith}, \& {Shiao}}]{Dong2021}
{Dong}, J., {Huang}, C.~X., {Dawson}, R.~I., {et~al.} 2021, \bibinfo{title}{{Warm Jupiters in TESS Full-frame Images: A Catalog and Observed Eccentricity Distribution for Year 1},} \apjs, 255, 6, \dodoi{10.3847/1538-4365/abf73c}

\bibitem[{K. {El-Badry} {et~al.}(2024){El-Badry}, {Lam}, {Holl}, {Halbwachs}, {Rix}, {Mazeh}, \& {Shahaf}}]{ElBadry2024}
{El-Badry}, K., {Lam}, C., {Holl}, B., {et~al.} 2024, \bibinfo{title}{{A generative model for Gaia astrometric orbit catalogs: selection functions for binary stars, giant planets, and compact object companions},} The Open Journal of Astrophysics, 7, 100, \dodoi{10.33232/001c.125461}

\bibitem[{J.~I. {Espinoza-Retamal} {et~al.}(2023){Espinoza-Retamal}, {Zhu}, \& {Petrovich}}]{Espinoza-Retamal2023}
{Espinoza-Retamal}, J.~I., {Zhu}, W., \& {Petrovich}, C. 2023, \bibinfo{title}{{Prospects from TESS and Gaia to Constrain the Flatness of Planetary Systems},} \aj, 166, 231, \dodoi{10.3847/1538-3881/ad00b9}

\bibitem[{D.~C. {Fabrycky} {et~al.}(2014){Fabrycky}, {Lissauer}, {Ragozzine}, {Rowe}, {Steffen}, {Agol}, {Barclay}, {Batalha}, {Borucki}, {Ciardi}, {Ford}, {Gautier}, {Geary}, {Holman}, {Jenkins}, {Li}, {Morehead}, {Morris}, {Shporer}, {Smith}, {Still}, \& {Van Cleve}}]{Fabrycky2014}
{Fabrycky}, D.~C., {Lissauer}, J.~J., {Ragozzine}, D., {et~al.} 2014, \bibinfo{title}{{Architecture of Kepler's Multi-transiting Systems. II. New Investigations with Twice as Many Candidates},} \apj, 790, 146, \dodoi{10.1088/0004-637X/790/2/146}

\bibitem[{J. {Fang} \& J.-L. {Margot}(2012){Fang} \& {Margot}}]{Fang&Margot2012}
{Fang}, J., \& {Margot}, J.-L. 2012, \bibinfo{title}{{Architecture of Planetary Systems Based on Kepler Data: Number of Planets and Coplanarity},} \apj, 761, 92, \dodoi{10.1088/0004-637X/761/2/92}

\bibitem[{{Gaia Collaboration} {et~al.}(2026{\natexlab{a}}){Gaia Collaboration}, Brown, Vallenari, {et~al.}}]{DR4content}
{Gaia Collaboration}, Brown, A. G.~A., Vallenari, A., {et~al.} 2026{\natexlab{a}}, {Gaia Data Release 4: Content and Properties},, ESA/Gaia/DPAC preprint, DR4-DPACP-297 \url{https://www.cosmos.esa.int/web/gaia/dr4-papers}

\bibitem[{{Gaia Collaboration} {et~al.}(2026{\natexlab{b}}){Gaia Collaboration}, Hern{\'a}ndez, Lindegren, Klioner, {et~al.}}]{Hernandez2026}
{Gaia Collaboration}, Hern{\'a}ndez, J., Lindegren, L., Klioner, S., {et~al.} 2026{\natexlab{b}}, \bibinfo{title}{{Gaia Data Release 4. The astrometric solution},} \aap, \dodoi{10.1051/0004-6361/202662345}

\bibitem[{{Gaia Collaboration} {et~al.}(2026{\natexlab{c}}){Gaia Collaboration}, Sozzetti, Pinamonti, {et~al.}}]{Sozzetti2026}
{Gaia Collaboration}, Sozzetti, A., Pinamonti, M., {et~al.} 2026{\natexlab{c}}, {Gaia Data Release 4: The Exoplanet Candidate Catalogue},, ESA/Gaia/DPAC preprint, DR4-DPACP-292 \url{https://www.cosmos.esa.int/web/gaia/dr4-papers}

\bibitem[{D.~W. {Hogg} {et~al.}(2010){Hogg}, {Myers}, \& {Bovy}}]{Hogg2010}
{Hogg}, D.~W., {Myers}, A.~D., \& {Bovy}, J. 2010, \bibinfo{title}{{Inferring the Eccentricity Distribution},} \apj, 725, 2166, \dodoi{10.1088/0004-637X/725/2/2166}

\bibitem[{B. {Holl} {et~al.}(2023){Holl}, {Sozzetti}, {Sahlmann}, {Giacobbe}, {S{\'e}gransan}, {Unger}, {Delisle}, {Barbato}, {Lattanzi}, {Morbidelli}, \& et~al.}]{Holl2023}
{Holl}, B., {Sozzetti}, A., {Sahlmann}, J., {et~al.} 2023, \bibinfo{title}{{Gaia Data Release 3. Astrometric orbit determination with Markov chain Monte Carlo and genetic algorithms: Systems with stellar, sub-stellar, and planetary mass companions},} \aap, 674, A10, \dodoi{10.1051/0004-6361/202244161}

\bibitem[{D.~M. {Kipping}(2013){Kipping}}]{Kipping2013}
{Kipping}, D.~M. 2013, \bibinfo{title}{{Parametrizing the exoplanet eccentricity distribution with the beta distribution.},} \mnras, 434, L51, \dodoi{10.1093/mnrasl/slt075}

\bibitem[{M. {Konacki} \& A. {Wolszczan}(2003){Konacki} \& {Wolszczan}}]{Konacki2003}
{Konacki}, M., \& {Wolszczan}, A. 2003, \bibinfo{title}{{Masses and Orbital Inclinations of Planets in the PSR B1257+12 System},} \apjl, 591, L147, \dodoi{10.1086/377093}

\bibitem[{S. {Kraus} {et~al.}(2020){Kraus}, {Kreplin}, {Young}, {Bate}, {Monnier}, {Harries}, {Avenhaus}, {Kluska}, {Laws}, {Rich}, {Willson}, {Aarnio}, {Adams}, {Andrews}, {Anugu}, {Bae}, {ten Brummelaar}, {Calvet}, {Cur{\'e}}, {Davies}, {Ennis}, {Espaillat}, {Gardner}, {Hartmann}, {Hinkley}, {Labdon}, {Lanthermann}, {LeBouquin}, {Schaefer}, {Setterholm}, {Wilner}, \& {Zhu}}]{Kraus2020}
{Kraus}, S., {Kreplin}, A., {Young}, A.~K., {et~al.} 2020, \bibinfo{title}{{A triple-star system with a misaligned and warped circumstellar disk shaped by disk tearing},} Science, 369, 1233, \dodoi{10.1126/science.aba4633}

\bibitem[{M. {Kuffmeier} {et~al.}(2021){Kuffmeier}, {Dullemond}, {Reissl}, \& {Goicovic}}]{Kuffmeier2021}
{Kuffmeier}, M., {Dullemond}, C.~P., {Reissl}, S., \& {Goicovic}, F.~G. 2021, \bibinfo{title}{{Misaligned disks induced by infall},} \aap, 656, A161, \dodoi{10.1051/0004-6361/202039614}

\bibitem[{D. {Lai} \& B. {Pu}(2017){Lai} \& {Pu}}]{Lai&Pu2017}
{Lai}, D., \& {Pu}, B. 2017, \bibinfo{title}{{Hiding Planets behind a Big Friend: Mutual Inclinations of Multi-planet Systems with External Companions},} \aj, 153, 42, \dodoi{10.3847/1538-3881/153/1/42}

\bibitem[{C. {Lammers} \& J.~N. {Winn}(2026){Lammers} \& {Winn}}]{Lammers&Winn2026}
{Lammers}, C., \& {Winn}, J.~N. 2026, \bibinfo{title}{{On the Exoplanet Yield of Gaia Astrometry},} \aj, 171, 18, \dodoi{10.3847/1538-3881/ae21de}

\bibitem[{M.~H. {Lee} \& E.~W. {Thommes}(2009){Lee} \& {Thommes}}]{Lee&Thommes2009}
{Lee}, M.~H., \& {Thommes}, E.~W. 2009, \bibinfo{title}{{Planetary Migration and Eccentricity and Inclination Resonances in Extrasolar Planetary Systems},} \apj, 702, 1662, \dodoi{10.1088/0004-637X/702/2/1662}

\bibitem[{B.~E. {McArthur} {et~al.}(2010){McArthur}, {Benedict}, {Barnes}, {Martioli}, {Korzennik}, {Nelan}, \& {Butler}}]{McArthur2010}
{McArthur}, B.~E., {Benedict}, G.~F., {Barnes}, R., {et~al.} 2010, \bibinfo{title}{{New Observational Constraints on the {\ensuremath{\upsilon}} Andromedae System with Data from the Hubble Space Telescope and Hobby-Eberly Telescope},} \apj, 715, 1203, \dodoi{10.1088/0004-637X/715/2/1203}

\bibitem[{S.~M. {Mills} \& D.~C. {Fabrycky}(2017){Mills} \& {Fabrycky}}]{Mills&Fabrycky2017}
{Mills}, S.~M., \& {Fabrycky}, D.~C. 2017, \bibinfo{title}{{Kepler-108: A Mutually Inclined Giant Planet System},} \aj, 153, 45, \dodoi{10.3847/1538-3881/153/1/45}

\bibitem[{B.~E. {Nelson} {et~al.}(2016){Nelson}, {Robertson}, {Payne}, {Pritchard}, {Deck}, {Ford}, {Wright}, \& {Isaacson}}]{Nelson2016}
{Nelson}, B.~E., {Robertson}, P.~M., {Payne}, M.~J., {et~al.} 2016, \bibinfo{title}{{An empirically derived three-dimensional Laplace resonance in the Gliese 876 planetary system},} \mnras, 455, 2484, \dodoi{10.1093/mnras/stv2367}

\bibitem[{D. {Nesvorn{\'y}} {et~al.}(2012){Nesvorn{\'y}}, {Kipping}, {Buchhave}, {Bakos}, {Hartman}, \& {Schmitt}}]{Nesvorny2012}
{Nesvorn{\'y}}, D., {Kipping}, D.~M., {Buchhave}, L.~A., {et~al.} 2012, \bibinfo{title}{{The Detection and Characterization of a Nontransiting Planet by Transit Timing Variations},} Science, 336, 1133, \dodoi{10.1126/science.1221141}

\bibitem[{S.~N. {Raymond} {et~al.}(2010){Raymond}, {Armitage}, \& {Gorelick}}]{Raymond2010}
{Raymond}, S.~N., {Armitage}, P.~J., \& {Gorelick}, N. 2010, \bibinfo{title}{{Planet-Planet Scattering in Planetesimal Disks. II. Predictions for Outer Extrasolar Planetary Systems},} \apj, 711, 772, \dodoi{10.1088/0004-637X/711/2/772}

\bibitem[{H. {Rein} \& S.-F. {Liu}(2012){Rein} \& {Liu}}]{Rein&Liu2012}
{Rein}, H., \& {Liu}, S.-F. 2012, \bibinfo{title}{{REBOUND: an open-source multi-purpose N-body code for collisional dynamics},} \aap, 537, A128, \dodoi{10.1051/0004-6361/201118085}

\bibitem[{H. {Rein} \& D. {Tamayo}(2015){Rein} \& {Tamayo}}]{Rein&Tamayo2015}
{Rein}, H., \& {Tamayo}, D. 2015, \bibinfo{title}{{WHFAST: a fast and unbiased implementation of a symplectic Wisdom-Holman integrator for long-term gravitational simulations},} \mnras, 452, 376, \dodoi{10.1093/mnras/stv1257}

\bibitem[{R. {Sanchis-Ojeda} {et~al.}(2012){Sanchis-Ojeda}, {Fabrycky}, {Winn}, {Barclay}, {Clarke}, {Ford}, {Fortney}, {Geary}, {Holman}, {Howard}, {Jenkins}, {Koch}, {Lissauer}, {Marcy}, {Mullally}, {Ragozzine}, {Seader}, {Still}, \& {Thompson}}]{SanchisOjeda2012}
{Sanchis-Ojeda}, R., {Fabrycky}, D.~C., {Winn}, J.~N., {et~al.} 2012, \bibinfo{title}{{Alignment of the stellar spin with the orbits of a three-planet system},} \nat, 487, 449, \dodoi{10.1038/nature11301}

\bibitem[{T. {Sang} {et~al.}(2026){Sang}, {Xiao}, {Cao}, {Teng}, {Liu}, {Wang}, {Liu}, {Zhao}, {Zhai}, {Feng}, \& {Liu}}]{Sang2026}
{Sang}, T., {Xiao}, G.-Y., {Cao}, Y.-Y., {et~al.} 2026, \bibinfo{title}{{The 3D Architecture of a Pair of 6:1 Resonant Brown Dwarfs around the Naked-eye Star {\ensuremath{\nu}} Ophiuchi},} Research in Astronomy and Astrophysics, 26, 085016, \dodoi{10.1088/1674-4527/ae7f8a}

\bibitem[{K. {Schultz} {et~al.}(2021){Schultz}, {Spalding}, \& {Batygin}}]{Schultz2021}
{Schultz}, K., {Spalding}, C., \& {Batygin}, K. 2021, \bibinfo{title}{{The distribution of mutual inclinations arising from the stellar quadrupole moment},} \mnras, 506, 2999, \dodoi{10.1093/mnras/stab1899}

\bibitem[{C. {Simbulan} {et~al.}(2017){Simbulan}, {Tamayo}, {Petrovich}, {Rein}, \& {Murray}}]{Simbulan2017}
{Simbulan}, C., {Tamayo}, D., {Petrovich}, C., {Rein}, H., \& {Murray}, N. 2017, \bibinfo{title}{{Connecting HL Tau to the observed exoplanet sample},} \mnras, 469, 3337, \dodoi{10.1093/mnras/stx772}

\bibitem[{J.~S. {Speagle}(2020){Speagle}}]{Speagle2020}
{Speagle}, J.~S. 2020, \bibinfo{title}{{DYNESTY: a dynamic nested sampling package for estimating Bayesian posteriors and evidences},} \mnras, 493, 3132, \dodoi{10.1093/mnras/staa278}

\bibitem[{C. {Terquem}(2013){Terquem}}]{Terquem2013}
{Terquem}, C. 2013, \bibinfo{title}{{The effects of disc warping on the inclination of planetary orbits},} \mnras, 435, 798, \dodoi{10.1093/mnras/stt1355}

\bibitem[{I. {Thies} {et~al.}(2011){Thies}, {Kroupa}, {Goodwin}, {Stamatellos}, \& {Whitworth}}]{Thies2011}
{Thies}, I., {Kroupa}, P., {Goodwin}, S.~P., {Stamatellos}, D., \& {Whitworth}, A.~P. 2011, \bibinfo{title}{{A natural formation scenario for misaligned and short-period eccentric extrasolar planets},} \mnras, 417, 1817, \dodoi{10.1111/j.1365-2966.2011.19390.x}

\bibitem[{E.~W. {Thommes} \& J.~J. {Lissauer}(2003){Thommes} \& {Lissauer}}]{Thommes&Lissauer2003}
{Thommes}, E.~W., \& {Lissauer}, J.~J. 2003, \bibinfo{title}{{Resonant Inclination Excitation of Migrating Giant Planets},} \apj, 597, 566, \dodoi{10.1086/378317}

\bibitem[{G.-Y. {Xiao} {et~al.}(2026{\natexlab{a}}){Xiao}, {Feng}, {Butler}, {Teske}, {Shectman}, {Crane}, \& {Wang}}]{Xiao2026b}
{Xiao}, G.-Y., {Feng}, F., {Butler}, R.~P., {et~al.} 2026{\natexlab{a}}, \bibinfo{title}{{HD 164604 c: A Second Giant Planet on a 15 Yr Orbit and Constraints on the Planet─Planet Mutual Inclination},} \aj, 171, 209, \dodoi{10.3847/1538-3881/ae4490}

\bibitem[{G.-Y. {Xiao} {et~al.}(2026{\natexlab{b}}){Xiao}, {Teng}, {Huang}, {Feng}, {Lai}, {Dai}, \& {Liu}}]{Xiao2026a}
{Xiao}, G.-Y., {Teng}, H.-Y., {Huang}, X., {et~al.} 2026{\natexlab{b}}, \bibinfo{title}{{Transiting Planetary Systems with Distant Giant Companions Remain Moderately Coplanar},} \apjl, 1009, L6, \dodoi{10.3847/2041-8213/aea15e}

\bibitem[{J.~W. {Xuan} \& M.~C. {Wyatt}(2020){Xuan} \& {Wyatt}}]{Xuan&Wyatt2020}
{Xuan}, J.~W., \& {Wyatt}, M.~C. 2020, \bibinfo{title}{{Evidence for a high mutual inclination between the cold Jupiter and transiting super Earth orbiting {\ensuremath{\pi}} Men},} \mnras, 497, 2096, \dodoi{10.1093/mnras/staa2033}

\bibitem[{J.~J. {Zanazzi} \& E. {Chiang}(2024){Zanazzi} \& {Chiang}}]{Zanazzi&Chiang2024}
{Zanazzi}, J.~J., \& {Chiang}, E. 2024, \bibinfo{title}{{Sweeping secular resonances and giant planet inclinations in transition discs},} \mnras, 527, 7203, \dodoi{10.1093/mnras/stad3066}

\end{thebibliography}
\bibliographystyle{aasjournalv7}

\end{document}